\documentclass[reprint,
 amsmath,amssymb,
 aps,
]{revtex4-2}

\usepackage{graphicx}
\usepackage[inkscapelatex=false]{svg}
\usepackage{dcolumn}
\usepackage{bm}
\usepackage{subcaption} 
\usepackage{float}
\usepackage[utf8]{inputenc}
\usepackage{textgreek}
\usepackage{booktabs}

\begin{document}

\preprint{APS/123-QED}

\title{Measurement of the Isomeric Yield Ratio of Xenon-135m from Neutron Capture on Xenon-134}

\author{Grace Martin}
\email{gamartin@udallas.edu}
\affiliation{University of Dallas}
\author{Julian Herrera}
\affiliation{University of Dallas}
\author{Zachary Boor}
\affiliation{University of Dallas}
\author{Jacob Moldenhauer}
\affiliation{University of Dallas}
\author{Lauren Miller}
\affiliation{The University of Texas at Austin}
\author{Ivy Seidel}
\affiliation{The University of Texas at Austin}
\author{Khiloni Shah}
\altaffiliation[Now at ]{Los Alamos National Laboratory.}
\affiliation{The University of Texas at Austin}
\author{Donald Nolting}
\affiliation{The University of Texas at Austin}
\author{William Charlton}
\affiliation{The University of Texas at Austin}
\author{Will Flanagan}
\email{will.flanagan@austin.utexas.edu}
\altaffiliation[Also affiliated at ]{University of Dallas Physics Department.}
\affiliation{The University of Texas at Austin}

\begin{abstract}
The isomeric yield ratio (IYR) of the $^{134}$Xe$(n,\gamma)^{135}$Xe reaction
sets how much $^{135}$Xe is produced in its 15.29-min metastable state
($^{135\mathrm{m}}$Xe, 526.6~keV) relative to its ground state, a quantity
relevant to $^{135}$Xe reactor inventories that has been measured only a few
times. Isotopically enriched $^{134}$Xe was irradiated in three positions of the
UT Austin TRIGA Mark II reactor (3EL, CT, and tPNT), spanning thermal flux
fractions from $47.7\%$ to $66.5\%$, and the 526.6-to-249.8~keV count-rate ratio
was recorded by an HPGe detector via $\gamma$-ray spectroscopy and fit with analytical solutions
to the Bateman equations. The three effective isomeric yield ratios are
$\mathrm{IYR_{eff}} = 0.01652 \pm 0.00035$ (3EL),
$0.02039 \pm 0.00060$ (CT), and
$0.01718 \pm 0.00042$ (tPNT). The measured values are
presented alongside the prior measurement of Belov~et~al.\ ($0.013 \pm 0.002$)
and TALYS statistical-model predictions. 
The principal result of this work is the measurement and analysis method itself which will be a baseline for future measurements.
\end{abstract}

\maketitle


\section{Introduction}
 
Xenon-135 ($^{135}$Xe) has the largest thermal neutron absorption cross section of any nuclide measured so far, $\sigma_{2200}\approx2.6\times10^{6}$~b
\cite{Mughabghab2018}, roughly four thousand times that of $^{235}$U. This makes it the dominant fission-product poison in thermal reactors. Produced in small part directly in fission but overwhelmingly ($\sim\!95\%$) through the $\beta^-$ decay of the fission product $^{135}$I, $^{135}$Xe accumulates during operation and drives the
reactivity transients that constrain reactor startup and power maneuvering \cite{Lamarsh2001}. Additionally, $^{135}$Xe is one of the four radioxenon isotopes monitored by the Comprehensive Nuclear-Test-Ban Treaty international monitoring system, where its activity relative to the other xenon isotopes helps discriminate a nuclear explosion from civilian releases
\cite{Kalinowski2010}. Despite this broad relevance, the branching of $^{135}$Xe
production between its ground and metastable states has been sparsely characterized.
 
\begin{figure}[H]
\centering
\includegraphics[width=\columnwidth]{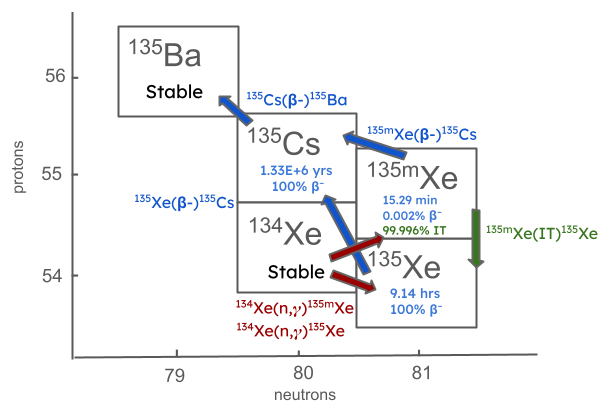}
\caption{\label{fig:nuclide}%
Capture and decay paths relevant to this measurement.
Neutron capture reactions are shown in red. The isomeric transition of $^{135\mathrm{m}}$Xe to $^{135}$Xe is shown in green. Beta decays are shown in blue.}
\end{figure}

A neutron-capture measurement uses $\gamma$-ray spectroscopy to quantify the
reaction products formed during irradiation, whose decay chains are defined with precision. When bombarded by a neutron flux, $^{134}$Xe undergoes $^{134}\mathrm{Xe}(n,\gamma)^{135}\mathrm{Xe}$ \cite{Mughabghab2018}. The resulting
$^{135}$Xe compound nucleus is de-excited through a $\gamma$-cascade to
either the ground state, $^{135\mathrm{g}}$Xe, or a metastable state,
$^{135\mathrm{m}}$Xe, at a rate defined as the isomeric yield ratio,
\begin{equation}
  \mathrm{IYR} \;\equiv\;
  \frac{^{134}\mathrm{Xe}(n,\gamma)\,^{135\mathrm{m}}\mathrm{Xe}}
       {^{134}\mathrm{Xe}(n,\gamma)\,^{135(\mathrm{m,g})}\mathrm{Xe}} .
  \label{eq:iyrdef}
\end{equation}
The metastable state ($J^\pi = 11/2^-$) lies 526.6~keV above the ground state
($J^\pi = 3/2^+$) and decays predominantly by isomeric transition with a half-life
of 15.29~min \cite{Singh2008}. The metastable state emits a characteristic 526.6~keV $\gamma$-ray,
and its short half-life motivates prompt counting after irradiation. The ground
state is measured simultaneously through its most intense $\gamma$-line at 249.8~keV coincident with $\beta^-$ decay. The relevant capture and decay paths are summarized in
Figure~\ref{fig:nuclide}.

A measurement of this isomeric yield ratio is of interest for several reasons.
First, accurate prediction of $^{135}$Xe inventories and reactivity transients
depends on the production split between the two states, since the metastable state
feeds the ground state on a $\sim\!15$-min delay due to the large difference in spin states \cite{Lamarsh2001}. Second, the isomeric yield ratio is a sensitive probe of the spin distribution of the compound nucleus and of the $\gamma$-ray cascade that de-excites it. These are quantities that statistical nuclear-reaction models carry with substantial uncertainty, and which ordinary capture cross sections do not constrain \cite{VandenboschHuizenga1960, WalkerDracoulis1999}. Third, the
$^{135}$Xe source term relevant to radioxenon monitoring likewise depends on the isomeric production \cite{Kalinowski2010}. Finally, the thermal isomeric ratio of
$^{134}\mathrm{Xe}(n,\gamma)^{135}\mathrm{Xe}$ has not been measured since 2001 with an uncertainty of 15\%\ , motivating a modern determination with well-characterized neutron fields.  We fit the full time dependence of the $526.6$-to-$249.8$~keV count-rate ratio to the Bateman solutions with a penalized MINUIT likelihood.

\section{Background}
 
The isomeric yield ratio of the $^{134}\mathrm{Xe}(n,\gamma)^{135}\mathrm{Xe}$
reaction has been reported three times. Kondaiah measured it as
$0.0113 \pm 0.0014$ in 1968 \cite{Kondaiah1968}; Beer obtained
$0.011 \pm 0.004$ in 1991 \cite{Beer1991}; and Belov reported
$0.013 \pm 0.002$ in 2001 \cite{Belov2001}. The three values are in rough agreement, with the Belov result lying just outside the quoted uncertainties of the earlier two. These measurements were made in different, and in the earlier cases uncharacterized, neutron fields and under differing experimental conditions, which complicates a direct comparison among them.
 
On the theory side, the nuclear-reaction model code TALYS \cite{Koning2023talys},
which applies the Hauser--Feshbach statistical model \cite{HauserFeshbach1952},
predicts a thermal isomeric yield ratio of $0.00498$ for its default
level-density and $\gamma$-strength parameterization. Because $^{134}$Xe has
spin-parity $0^+$, thermal neutron capture proceeds in the $s$-wave channel and forms a $J^\pi = 1/2^+$ compound state. The subsequent branching to the high-spin $11/2^-$ metastable state is governed by the angular momentum carried through the $\gamma$-cascade, which makes the isomeric yield ratio particularly sensitive to the spin-dependence of the nuclear level density
\cite{VandenboschHuizenga1960}.

\section{Experimental Setup}

Isotopically-enriched $^{134}$Xe was used for this experiment. Three different methods of sample irradiation and transfer were used in order to better assess the accuracy of our results. For each method, a sample of xenon gas was irradiated in a different part of UT Austin's TRIGA Mark II nuclear reactor, the central thimble (CT), at the center of the core; 3EL, a dry in-core irradiation facility spanning three fuel-element positions in the core grid; and tPNT, a pneumatic transfer system that delivers samples to the outer ring the reactor core. Because each sample was irradiated in a different part of the reactor, each experienced a different neutron flux, so
dosimetry wires were used to characterize the flux of each run. The same high-purity germanium (HPGe) $\gamma$-ray detector setup was used for data collection in all three methods, an ORTEC GMX Series HPGe Coaxial Detector System surrounded by an ORTEC High Performance Low Background Lead Shield and connected to a Dspec-50 MCA.

We performed the first method on July 3, 2025. $^{134}$Xe gas was pumped into a
Teflon container with 15~ml internal volume. The sample was then lowered into 3EL and irradiated for 100 seconds at a nominal reactor power of 100~kW. After irradiation it was pulled out and the container was connected
to a Teflon cylinder of 150~ml volume. The cylinder was placed onto a 3D-printed stand inside the
$\gamma$-ray detector shield for counting. 
Spectroscopy data was then collected in list mode format for 121 hours. 

On August 1, 2025, we executed the second method. $^{134}$Xe gas was cryogenically
trapped into a 1~ml high-purity quartz ampoule. The sample was lowered into CT and irradiated for 1 hour at a nominal power of 100~kW. To account for the now-activated quartz
ampoule after irradiation, the gas was transferred into another quartz ampoule immersed in liquid nitrogen and flame sealed.
This had to be done quickly due to the 15-minute half-life of $^{135\text{m}}$Xe, and it significantly reduced background counts for the analysis. The sample was then placed on a stand 20~cm above the detector.

Finally, we carried out the third method on January 16, 2026. $^{134}$Xe was again cryogenically
trapped into a quartz ampoule. The sample was loaded into tPNT and pneumatically transferred into the
reactor, where it was irradiated for 10 seconds at a nominal reactor power of
900~kW. To account for the activated ampoule the gas was expanded into the same 150 ml chamber used for the CT irradiation and counted on the same stand and in the same manner within the $\gamma$-ray detector shield.  The methods and parameters varied in each method are displayed in Table \ref{tab:method variables}.


\begin{table*}
\caption{\label{tab:method variables} Parameters varied per method.}
\begin{ruledtabular}
\begin{tabular}{lccc}
Method & 1 & 2 & 3 \\
\hline
Irradiation Facility & 3EL & CT & tPNT \\
Length of Irradiation (s) & 105 & 3610 & 10 \\
Nominal Reactor Power (kW) & 100 & 100 & 900 \\
Irradiation Container & 15 ml Teflon container & Quartz ampoule & Quartz ampoule \\
Counting Container & 150 ml Teflon cylinder & Quartz ampoule & 150 ml Teflon cylinder \\
\end{tabular}
\end{ruledtabular}
\end{table*}

\begin{figure*}[t]
    \centering
    \begin{subfigure}[t]{0.32\textwidth}
        \centering
        \includegraphics[width=\textwidth]{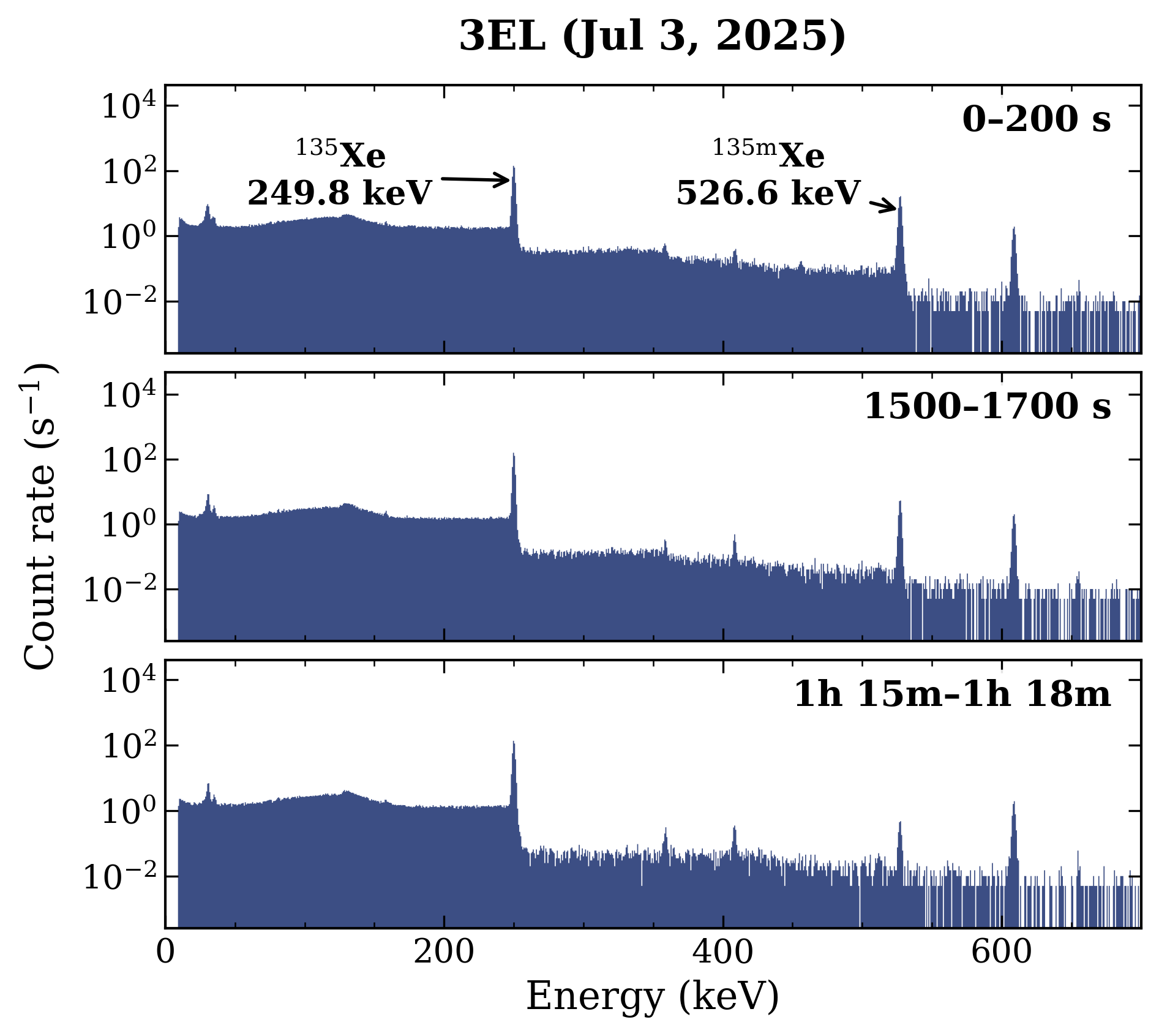}
        \caption{3EL (Jul 3, 2025)}
        \label{fig:spec_3el}
    \end{subfigure}
    \hfill
    \begin{subfigure}[t]{0.32\textwidth}
        \centering
        \includegraphics[width=\textwidth]{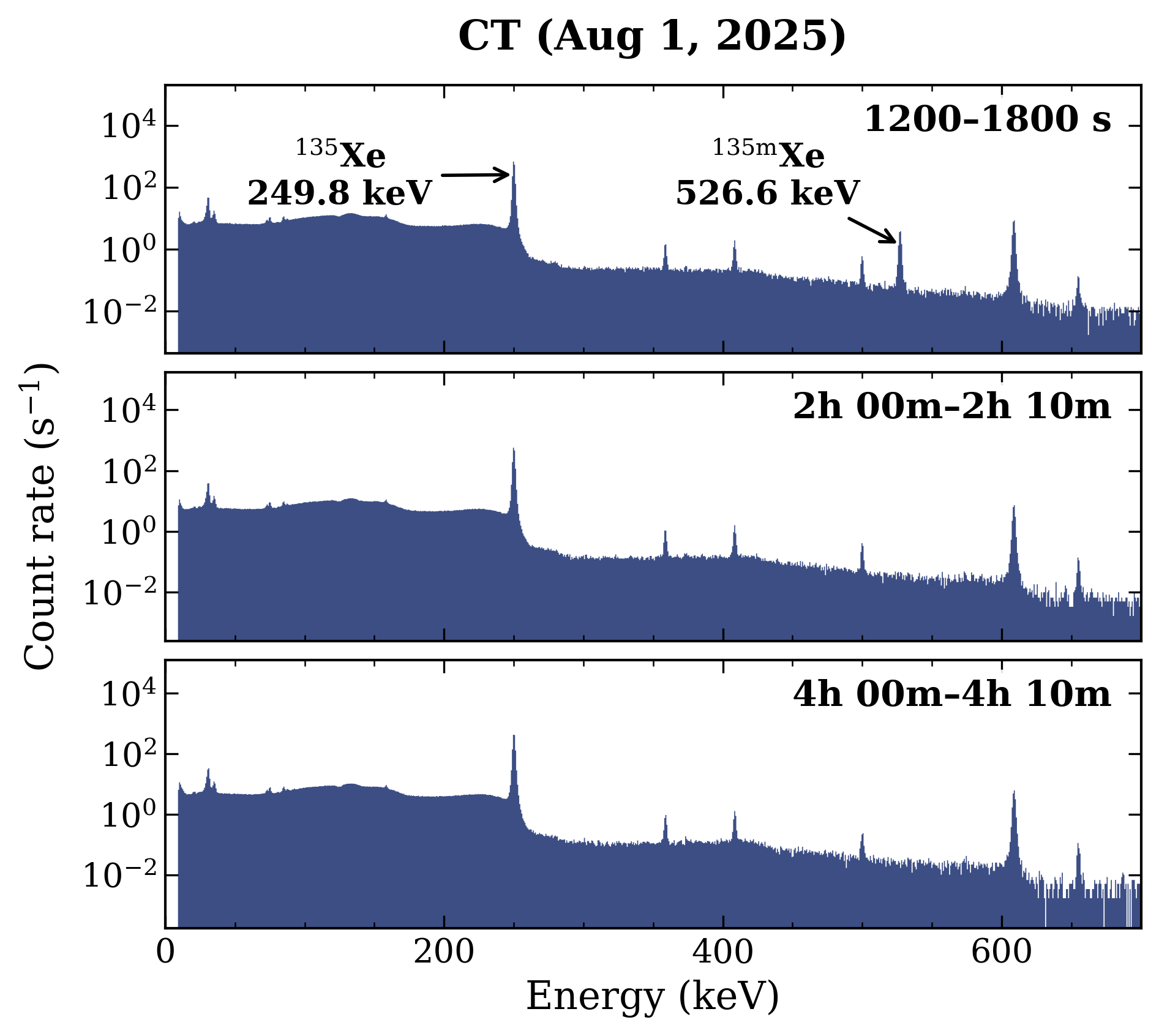}
        \caption{CT (Aug 1, 2025)}
        \label{fig:spec_ct}
    \end{subfigure}
    \hfill
    \begin{subfigure}[t]{0.32\textwidth}
        \centering
        \includegraphics[width=\textwidth]{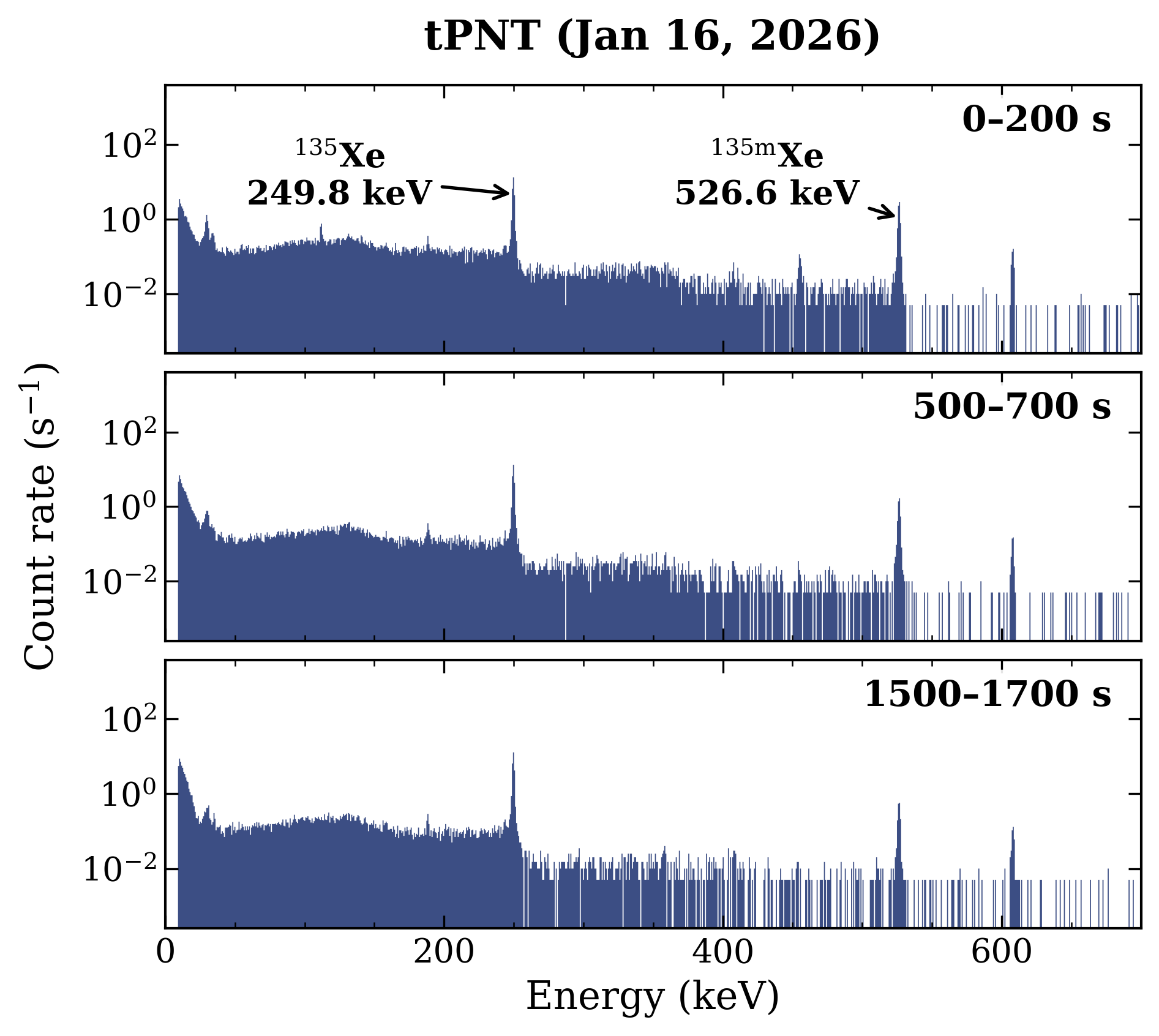}
        \caption{tPNT (Jan 16, 2026)}
        \label{fig:spec_tpnt}
    \end{subfigure}
   \caption{HPGe $\gamma$-ray spectra at three time windows after irradiation for each dataset, corrected for dead time. The time windows differ between datasets because each is scaled to that dataset's irradiation time (105\ s for 3EL, 3610\ s for CT, and 10\ s for tPNT). The $^{135}$Xe (249.8\ keV) and $^{135\mathrm{m}}$Xe (526.6\ keV) analysis lines are labeled; the 526.6\ keV line decays relative to 249.8\ keV with the 15.3\ min isomer half-life.}
    \label{fig:all_spectra}
\end{figure*}

\section{Analytical Methods}

\begin{figure*}[t]
    \centering
    \begin{subfigure}[t]{0.32\textwidth}
        \centering
        \includegraphics[width=\textwidth]{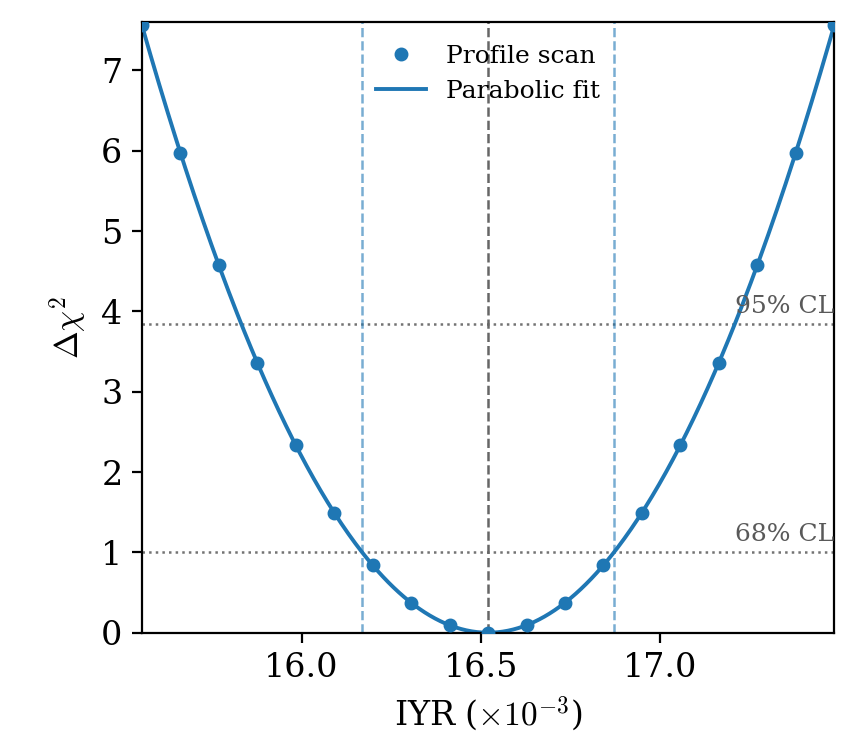}
        \caption{3EL IYR scan}
        \label{fig:jul3_fit}
    \end{subfigure}
    \hfill
    \begin{subfigure}[t]{0.32\textwidth}
        \centering
        \includegraphics[width=\textwidth]{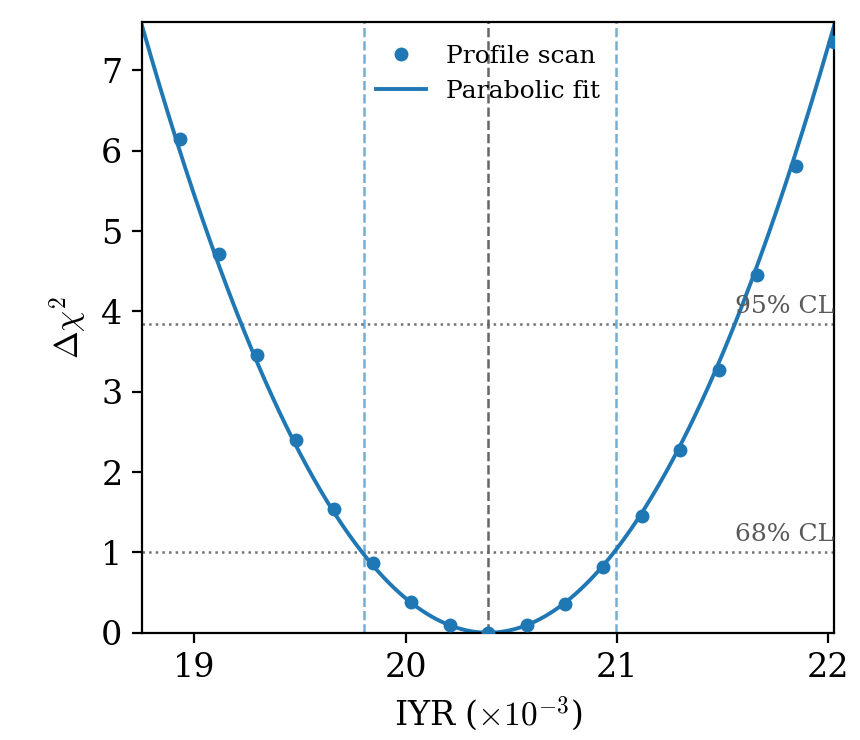}
        \caption{CT IYR scan}
        \label{fig:aug1_fit}
    \end{subfigure}
    \hfill
    \begin{subfigure}[t]{0.32\textwidth}
        \centering
        \includegraphics[width=\textwidth]{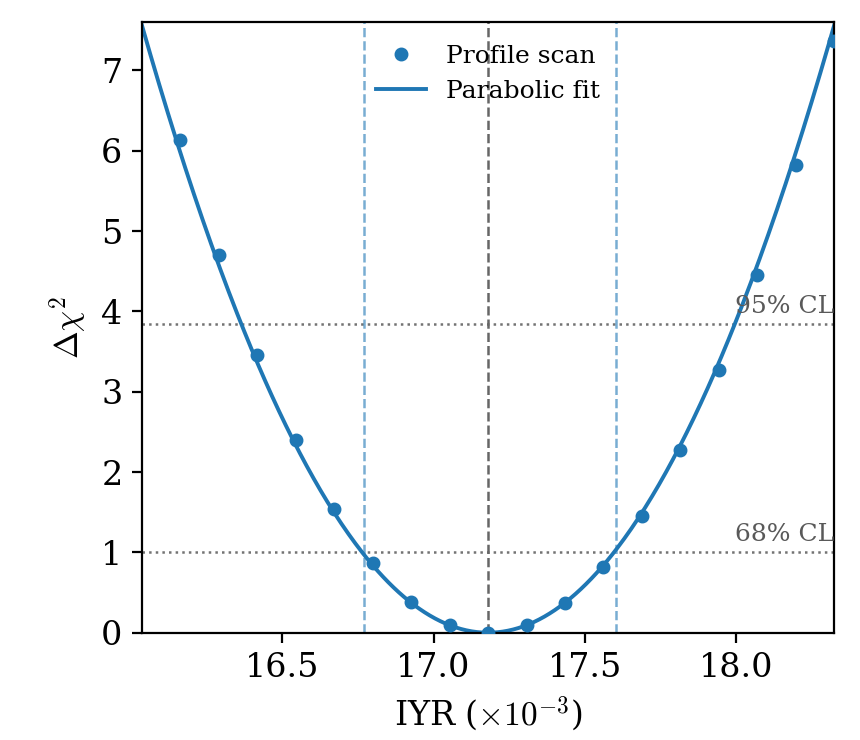}
        \caption{tPNT IYR scan}
        \label{fig:jan16_fit}
    \end{subfigure}
    \caption{Profile-likelihood scans of $\Delta\chi^2$ against the isomeric yield
        ratio for the (a)~3EL, (b)~CT, and (c)~tPNT irradiations. At each
        fixed IYR the nuisance parameters are re-minimized following
        Eq.~\eqref{eq:chi2}, so the points trace the profile $\chi^2$; the solid curve is
        a parabolic fit. The minimum of each curve gives the best-fit IYR, and the
        horizontal dashed lines at $\Delta\chi^2 = 1$ and $3.84$ mark the $68.3\%$ and
        $95\%$ confidence intervals.}
    \label{fig:all_fits}
\end{figure*}

Successive $\gamma$-ray spectra from the three different irradiations were recorded from the HPGe detector and separated into 50-second increments. The spectra were corrected for dead time, background subtracted, and significant peaks were fitted according to the procedures in the appendix~\ref{app:peak_fitting}.
The expected $\gamma$-ray peaks were immediately apparent (see Figure~\ref{fig:all_spectra}). The two analysis peaks were the 249.8~keV line, the highest-intensity $\gamma$-ray emitted in the $^{135}$Xe $\beta^-$ decay to $^{135}$Cs, and the 526.6~keV line, which identifies the isomeric transition of $^{135\mathrm{m}}$Xe to $^{135}$Xe. Both peaks were observed in all three irradiation runs.
Additional $^{135}$Xe cascade lines at 408.0~keV and 158.4~keV were also observed, consistent with the cascade $408\to250\to0$~keV decay sequence in $^{135}$Cs and providing independent confirmation of the $^{135\mathrm{g}}$Xe identification.
The 608.2~keV line, a secondary $^{135}$Xe $\gamma$-ray with an intensity of 2.90\%, was also observed~\cite{Singh2008}.

The time-evolving count rates of both peaks were fitted simultaneously to extract the relative production rates of $^{135\mathrm{g}}$Xe and $^{135\mathrm{m}}$Xe. The amounts of each, produced mainly by the $^{134}$Xe$(n,\gamma)^{135}$Xe reaction, are both proportional to the neutron flux, the $^{134}$Xe capture cross section, and the number of target atoms. By forming the ratio of the 526.6~keV to 249.8~keV count rates, the dependence on these common factors is minimized and the isomeric yield ratio is better isolated.

The count rates of both peaks were then modeled using analytical solutions to the Bateman equations, which describe the time-evolving populations of $^{135}$Xe and $^{135\mathrm{m}}$Xe during and
after irradiation. With the IYR defined as the fraction of $^{134}$Xe$(n,\gamma)$ captures that produce the metastable state, the predicted abundances during irradiation ($0 \leq t \leq t_\mathrm{irr}$) are:

\begin{align}
  N_m(t) &= \frac{\mathrm{IYR}\cdot P}{k_m}
             \left(1 - e^{-k_m t}\right)
  \label{eq:Nm_during} \\[4pt]
  N_g(t) &= \frac{(1-\mathrm{IYR})\cdot P}{k_g}
             \left(1 - e^{-k_g t}\right) \nonumber \\
          &\quad + \frac{b_\mathrm{IT}\,\lambda_m\,\mathrm{IYR}\cdot P}{k_m}
             \left[\frac{1 - e^{-k_g t}}{k_g}
             - \frac{e^{-k_m t} - e^{-k_g t}}{k_g - k_m}\right]
  \label{eq:Ng_during}
\end{align}

\noindent
where $N_m$ and $N_g$ are the number of $^{135\mathrm{m}}$Xe and $^{135\mathrm{g}}$Xe atoms, $\lambda_m$ and $\lambda_g$ are their radioactive decay constants, $I_{\gamma m}$ and $I_{\gamma g}$ are the $\gamma$-emission probabilities at 526.6~keV and 249.8~keV, respectively, and $P = \varphi\,\sigma_\mathrm{eff}\,N(^{134}\mathrm{Xe})$ is the total $^{135}$Xe production rate.
The second term of Eq.~\eqref{eq:Ng_during} accounts for the feed of $^{135\mathrm{g}}$Xe through the $^{135\mathrm{m}}$Xe isomeric transition, where $b_\mathrm{IT}$ is the isomeric-transition branching ratio (Table~\ref{tab:parameters}). Depletion of the $^{134}$Xe target during irradiation is included in the fit but is negligible ($\sigma_\mathrm{eff}\varphi\,t_\mathrm{irr} \lesssim 10^{-9}$).
The effective removal rates $k_m$ and $k_g$ account for both radioactive decay and neutron capture during irradiation:
\begin{equation}
  k_m = \lambda_m + \sigma_m\,\varphi, \qquad
  k_g = \lambda_g + \sigma_g\,\varphi
  \label{eq:krates}
\end{equation}
\noindent
where $\sigma_m$ and $\sigma_g$ are the neutron capture cross sections of $^{135\mathrm{m}}$Xe and $^{135\mathrm{g}}$Xe, respectively.

For measurements beginning after the end of irradiation (EOI runs), the production term $P$ vanishes and the removal rates reduce to $k_j\to\lambda_j$. With $t'$ denoting elapsed time since end of irradiation, the solutions become:
\begin{align}
  N_m(t') &= N_m^{\,\mathrm{EOI}}\,e^{-\lambda_m t'}
  \label{eq:Nm_after} \\[6pt]
  N_g(t') &= N_g^{\,\mathrm{EOI}}\,e^{-\lambda_g t'}
                      + \frac{b_\mathrm{IT}\,\lambda_m\,N_m^{\,\mathrm{EOI}}}{\lambda_m - \lambda_g}
             \!\left(e^{-\lambda_g t'} - e^{-\lambda_m t'}\right)
  \label{eq:Ng_after}
\end{align}

\noindent
where $N_m^{\,\mathrm{EOI}}$ and $N_g^{\,\mathrm{EOI}}$ are the abundances at the end of irradiation, evaluated from 
Eqs.~\eqref{eq:Nm_during}--\eqref{eq:Ng_during} at $t = t_\mathrm{irr}$.

Because the spectra are accumulated in discrete time bins rather than sampled instantaneously, the quantity modeled is the number of counts recorded in each bin. For a bin of width $t_c$, the counts from line $j$
are proportional to the number of decays in that interval,
$N_j(t)\,(1-e^{-\lambda_j t_c})$:
\begin{equation}
  C_j(t) = \varepsilon_j\,I_{\gamma j}\,N_j(t)\,\bigl(1 - e^{-\lambda_j t_c}\bigr),
  \label{eq:countrate}
\end{equation}
and the predicted ratio of the two lines is
\begin{equation}
  R(t) = \frac{C_{527}(t)}{C_{250}(t)}
       = \frac{\varepsilon_{527}\,I_{\gamma m}\,N_m(t)\,(1-e^{-\lambda_m t_c})}
              {\varepsilon_{250}\,I_{\gamma g}\,N_g(t)\,(1-e^{-\lambda_g t_c})},
  \label{eq:ratio}
\end{equation}
where $\varepsilon_{527}$ and $\varepsilon_{250}$ are the detector
efficiencies at 526.6 and 249.8~keV and $t_c = 50$~s is the counting-bin width. The factor $(1-e^{-\lambda_j t_c})$ reduces to $\lambda_j t_c$ when
$\lambda_j t_c \ll 1$, recovering the usual activity ratio; for
$^{135\mathrm{m}}$Xe, $\lambda_m t_c \approx 0.04$, so retaining the exact
form corrects the ratio at the few-percent level.

A $\chi^2$ minimization was performed to extract the IYR that best reproduces the measured time series. 
The $\chi^2$ function is:
\begin{multline}
  \chi^2\!\left(\mathrm{IYR},\,\boldsymbol{\theta}\right)
  = \sum_{i}
    \frac{\bigl[R_i^{\,\mathrm{obs}}
               - R_i^{\,\mathrm{pred}}(\mathrm{IYR},\,\boldsymbol{\theta})
          \bigr]^2}{\sigma_{R,i}^2} \\
  + \sum_{j}
    \frac{\left(\theta_j - \theta_j^{\,0}\right)^2}{\sigma_{\theta_j}^2},
  \label{eq:chi2}
\end{multline}

\noindent
where $R_i^{\,\mathrm{obs}}$ is the measured 526.6~keV-to-249.8~keV count-rate ratio in time bin $i$, $\sigma_{R,i}$ is its statistical uncertainty, $R_i^{\,\mathrm{pred}}$ is the model prediction from Eq.~\eqref{eq:ratio}, and
$\boldsymbol{\theta} = \{\varphi\sigma_\mathrm{eff},\,\ldots\}$ denotes the set of nuisance parameters with nominal values $\theta_j^{\,0}$ and uncertainties $\sigma_{\theta_j}$.
The Gaussian penalty terms~\cite{ParticleDataGroup:2020} allow each nuisance parameter to float during minimization, constrained to its accepted value with its uncertainty.
Although the common factor $\varphi\,\sigma_\mathrm{eff}\,N(^{134}\mathrm{Xe})$
cancels to first order in the count-rate ratio, the flux and effective cross section enter at second order through neutron absorption on the $^{135}$Xe species during irradiation, and are therefore retained as nuisance parameters.

\begin{figure*}
    \includegraphics[width=\textwidth]{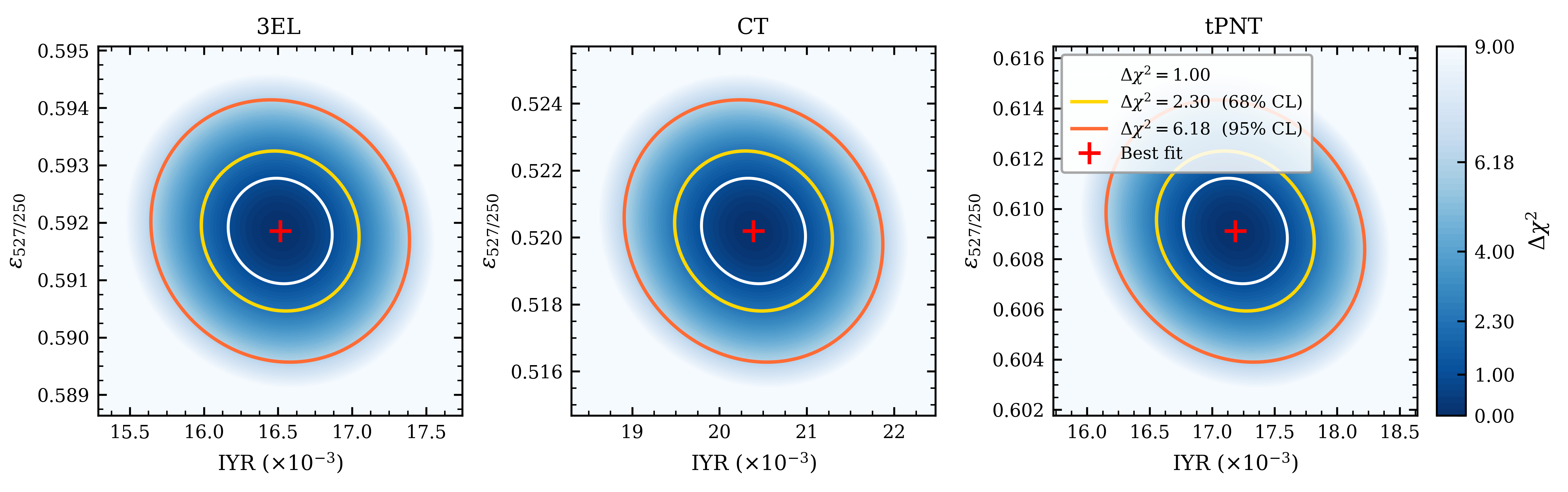}
    \caption{\label{fig:contour}%
Two-dimensional $\Delta\chi^2$ surface in the IYR--$\varepsilon_{527/250}$
plane for the 3EL (left), CT (center), and tPNT (right) datasets.
Contours mark $\Delta\chi^2 = 1.00$, $2.30$, and $6.18$, corresponding
to the 1D $1\sigma$ boundary and the 2D 68.3\% and 95.4\% confidence
regions, respectively.
The red cross indicates the best-fit values.}
\end{figure*}

The minimization was performed with the MINUIT package~\cite{James:1975dr,iminuit} (MIGRAD), and asymmetric $1\sigma$ intervals were obtained from profile-likelihood scans, which re-minimize all nuisance parameters at each fixed IYR (Fig.~\ref{fig:all_fits}); the $1\sigma$ and $95\%$ intervals correspond to $\Delta\chi^2 \leq 1.0$ and $3.84$~\cite{ParticleDataGroup:2020}. Two-dimensional $\chi^2$ contours illustrating the IYR--nuisance correlations are shown in Fig.~\ref{fig:contour}.

The three separate runs were performed at different irradiation positions in the UT Austin TRIGA Mark II reactor, and at different power levels (Table~\ref{tab:method variables}), so each has its own flux and spectrum. The tPNT spectrum (Jan~16) was produced with the SAND-II unfolding code~\cite{SANDII}, giving $\varphi = 3.93\times10^{12}$~n~cm$^{-2}$~s$^{-1}$, in agreement to 4\% with an independent STAYSL foil-monitor adjustment ($4.08\times10^{12}$)~\cite{Greenwood:2009}; we take this 4\% as the uncertainty. The 3EL (July~3) and CT (August~1) fluxes come from MCNP simulations of those positions, giving $3.08\times10^{12}$ and $3.18\times10^{12}$~n~cm$^{-2}$~s$^{-1}$. Without a dosimetry wire flux-unfolding to cross check, these values were assigned a conservative $\pm30\%$ normalization uncertainty. As noted above, the flux cancels to first order in the count-rate ratio, so this normalization uncertainty has little effect on the extracted IYR.

The reactor spectrum is not purely thermal. Partitioning each spectrum at 0.55~eV (the cadmium cutoff) and 0.11~MeV yields thermal, epithermal, and fast fractions that vary between runs (Table~\ref{tab:runs}).A single thermal cross section is insufficient for an accurate model, so a flux-weighted effective cross section was adopted,

\begin{equation}
  \sigma_\mathrm{eff}
  = \frac{\displaystyle\int_0^\infty \sigma(E)\,\varphi(E)\,\mathrm{d}E}
         {\displaystyle\int_0^\infty \varphi(E)\,\mathrm{d}E},
  \label{eq:sigeff}
\end{equation}

evaluated identically for all three spectra by integrating $\sigma(E)$ within each energy group, so the comparison is unbiased by their differing group structures (640 groups for the tPNT spectrum, about 90 for the others).
 
The $^{134}$Xe$(n,\gamma)$ production cross section is taken from ENDF/B-VII.1~\cite{Chadwick:2011} ($\sigma_{2200}=0.265\pm0.020$~b~\cite{Kondaiah1968,Mughabghab2018}, $\pm7.5\%$), and the $^{135}$Xe burnup cross section $\sigma_g$ from the evaluated resonance parameters~\cite{Chadwick:2011}, Doppler-broadened to 294~K ($\sigma_{2200}=2.65\times10^{6}$~b~\cite{Mughabghab2018}, $\pm6\%$). No measured $^{135\mathrm{m}}$Xe capture cross section exists, so $\sigma_m$ is modeled as $1/v$ from the TENDL estimate~\cite{Koning2019TENDL} with a conservative $\pm50\%$. This value is negligible, as $^{135\mathrm{m}}$Xe burns up by less than $0.1\%$ over these short irradiations. All values are listed in Table~\ref{tab:runs}.

The flux and the three cross sections enter the model only through the production and small burnup terms, so they are carried as independent nuisance parameters in Eq.~\eqref{eq:chi2}, each floated about its nominal value within the uncertainties above. Half-lives are from~\cite{Singh2008}, and the 526.6 and 249.8~keV emission probabilities from~\cite{Galan2008comments} and~\cite{Li2013}, respectively. The relative detection efficiency ratio $(\varepsilon_{527}/\varepsilon_{250})$ was determined from a $^{152}$Eu calibration source described in Section~\ref{sec:efficiency}).


The full set of nuisance parameters $\boldsymbol{\theta}$, with their nominal values and adopted uncertainties, is given in Table~\ref{tab:parameters}. Each of the three irradiations were analyzed independently, with its own spectrum-averaged inputs (Table~\ref{tab:runs}) and its own $\chi^2$ minimization, yielding a separate effective isomeric yield ratio, $\mathrm{IYR_{eff}}$, for each dataset.

Because the flux shape is not purely thermal, the IYR values obtained in this way are effective, spectrum-averaged ratios.

\begin{table}[t]
\centering
\small
\renewcommand{\arraystretch}{1.25}
\setlength{\tabcolsep}{4pt}
\caption{Neutron flux and effective cross sections for the 3EL, CT, and tPNT
irradiations. $\sigma_\mathrm{eff}$ is the
$^{134}$Xe$(n,\gamma)$ cross section; $\sigma_g$ and $\sigma_m$ are the $^{135}$Xe
and $^{135\mathrm{m}}$Xe burnup cross sections. The tPNT flux is foil-anchored
($\pm4\%$); the 3EL and CT fluxes are MCNP-only ($\pm30\%$).}
\label{tab:runs}
\begin{tabular}{lccc}
\hline\hline
Irradiation Facility & 3EL & CT & tPNT \\
Reactor Power & 100kW & 100kW & 900kW \\
\hline
$\varphi$ ($10^{12}$\,cm$^{-2}$s$^{-1}$)   & 3.08  & 3.18  & 3.93  \\
Thermal (\%)                               & 50.1  & 47.7  & 66.5  \\
Epithermal (\%)                            & 25.2  & 26.1  & 19.1  \\
Fast (\%)                                  & 24.7  & 26.2  & 14.4  \\
$\sigma_\mathrm{eff}$ ($10^{-25}$\,cm$^2$) & 1.202 & 1.072 & 1.560 \\
$\sigma_g$ ($10^{-18}$\,cm$^2$)            & 1.261 & 1.127 & 1.718 \\
$\sigma_m$ ($10^{-19}$\,cm$^2$)            & 4.779 & 4.201 & 6.451 \\
\hline\hline
\end{tabular}
\end{table}

\subsection{TALYS Sensitivity Study}
\label{sec:talys}
 
\begin{figure}
    \includegraphics[width=\columnwidth]{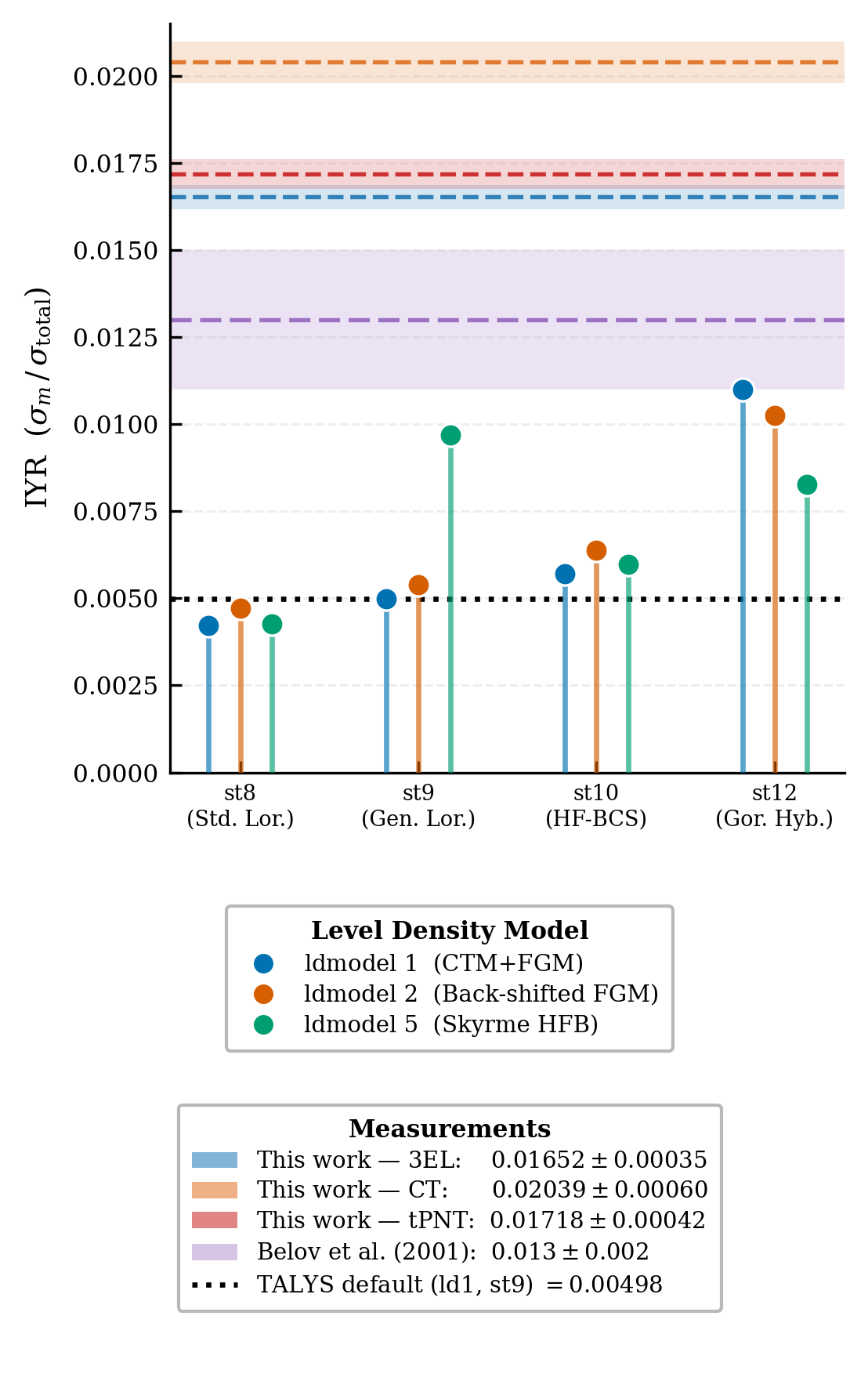}
    \caption{\label{fig:talys_lollipop}%
    TALYS~2.2 sensitivity study for the $^{134}$Xe$(n,\gamma)^{135}$Xe
    isomeric yield ratio at $E_n = 0.0253$~eV across four $\gamma$-ray
    strength function models and three level density models.
    Horizontal bands show the $1\sigma$ intervals of the three
    measurements reported in this work and the Belov et~al.\
    result~\cite{Belov2001}; the dotted line marks the TALYS default
    prediction (ldmodel~1, strength function~9).}
\end{figure}

The $^{134}$Xe$(n,\gamma)^{135}$Xe reaction was simulated with
TALYS~2.2~\cite{Koning2023talys}, which applies the Hauser--Feshbach statistical model~\cite{HauserFeshbach1952} to compute the partial cross sections $\sigma_m$ and $\sigma_g$ for populating the $^{135}$Xe metastable and ground states, from which $\mathrm{IYR} = \sigma_m/(\sigma_m + \sigma_g)$. Because the nuclear level
density (NLD) model and $\gamma$-ray strength function (GSF) carry significant model dependence, predictions were generated across three NLD models
(\texttt{ldmodel~1}: CTM+FGM; \texttt{ldmodel~2}: Back-shifted FGM; \texttt{ldmodel~5}: Skyrme HFB) and four GSF parameterizations (\texttt{st8}--\texttt{st12}), giving 12 combinations~\cite{Cannarozzo2023,Hue2026}.
At thermal energy the predicted IYR spans $0.00422$--$0.01100$ across these combinations, with the default combination (\texttt{ldmodel~1}, \texttt{strength~9})
predicting $0.00498$ (Fig.~\ref{fig:talys_lollipop}). Whereas the trend reported by   Cannarozzo~\cite{Cannarozzo2023} is that TALYS tends to \emph{over}predict isomeric yield ratios, for $^{135}$Xe the calculated values maily fall below the present measurements, suggesting the opposite behavior here. This comparison is included as a theoretical benchmark rather than a conclusion, and the apparent underprediction may warrant closer study in future work.

\subsection{Efficiency}
\label{sec:efficiency}
 
The relative detection efficiency at the two lines of interest was measured with a $^{152}$Eu calibration source for each measurement. To reproduce the geometry of the gaseous xenon
sample, the $^{152}$Eu in 7\% nitric acid was distributed throughout the counting
container on polystyrene balls so as to approximate a gas fill, following the approach of Wang~\cite{WANG2024}. Peak areas for 12 $^{152}$Eu $\gamma$-ray lines spanning 122--1408~keV were normalized by their known emission yields and fit with a
log--log efficiency curve. The curve was evaluated at the 249.8~keV and 526.6~keV $^{135}$Xe analysis energies, and their ratio gives the
relative detection efficiency of the metastable-state line to the ground-state line, $\varepsilon_{527}/\varepsilon_{250}$.

\begin{figure*}
    \includegraphics[width=\textwidth]{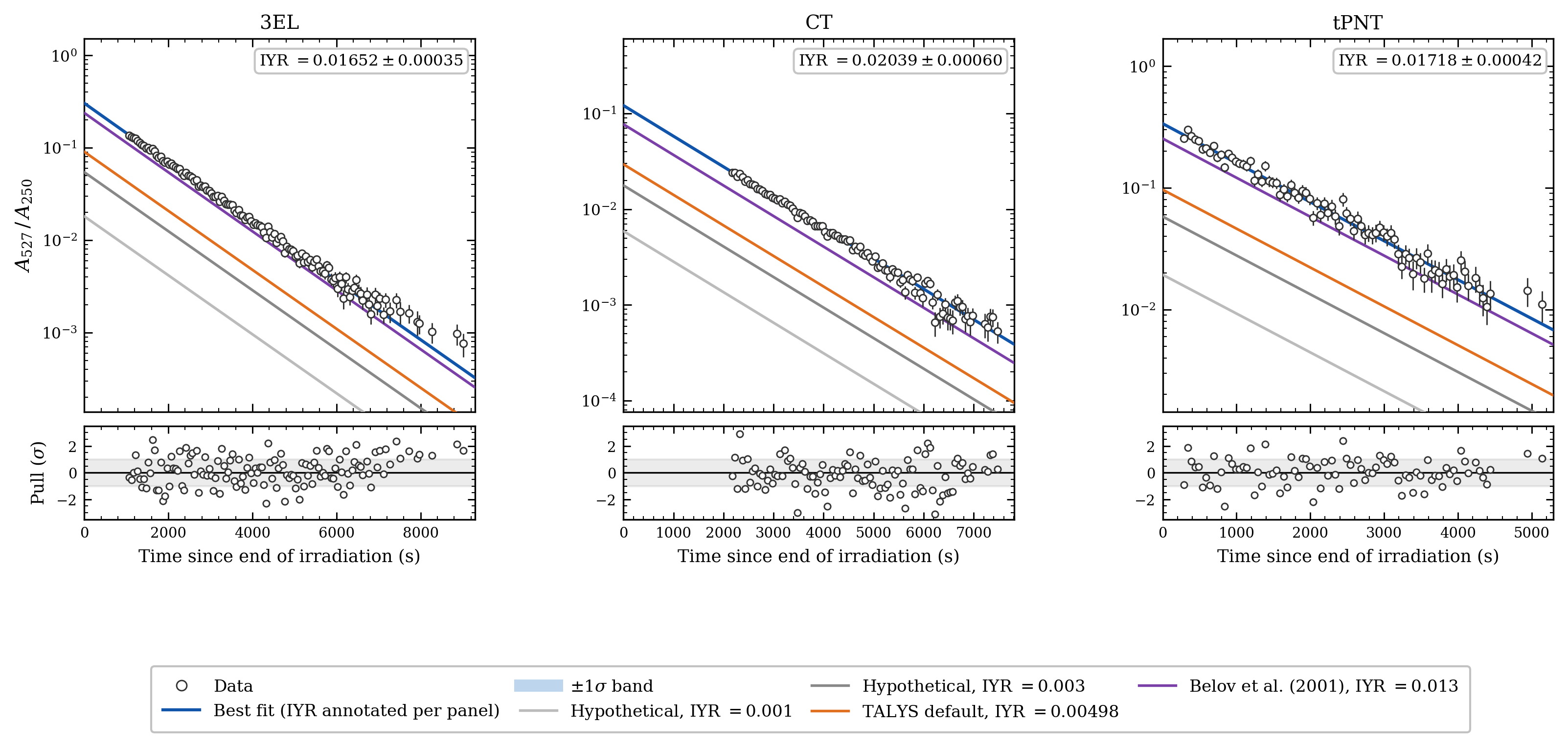}
    \caption{\label{fig:iyr_triple}%
    Measured $A_{527}/A_{250}$ count-rate ratio as a function of time since
    the end of irradiation for the 3EL (left), CT (center), and tPNT (right)
    datasets. Irradiation times were 105\ s (3EL), 3610\ s (CT), and 10\ s (tPNT).
    The solid blue line shows the best-fit Bateman model, with the
    isomeric yield ratio annotated in each panel.
    The orange line shows the TALYS~2.2 default prediction
    (IYR~$=0.00498$, ldmodel~1, strength function~9), and the purple
    line shows the prediction corresponding to the Belov et~al.\
    measurement~\cite{Belov2001} of IYR~$=0.013$. The gray lines show
    hypothetical IYR values of 0.001 and 0.003.
    Model curves begin at the end of irradiation; data begin once counting
    started after sample transfer.
    Residuals (pulls) normalized to the measurement uncertainty are
    shown in the lower panels.}
\end{figure*}

\section{Results}
\label{sec:results}
 
The count-rate ratio time series for each irradiation is well reproduced by the
Bateman model (Fig.~\ref{fig:iyr_triple}). The three independent fits yield
effective isomeric yield ratios of
$\mathrm{IYR_{eff}} = 0.01718 \pm 0.00042$ (Jan~16),
$0.01652 \pm 0.00035$ (Jul~3), and
$0.02039 \pm 0.00060$ (Aug~1), spanning $0.0165$--$0.0204$, with reduced
chi-squared values of $0.97$, $1.20$, and $1.30$, respectively
(Table~\ref{tab:results}). The fits are statistically acceptable, and each
nuisance parameter remains within a small fraction of a standard deviation of
its nominal value (Table~\ref{tab:parameters}), which confirms that the isomeric
ratio is fixed by the data rather than by the priors. The asymmetric $1\sigma$
intervals were obtained from the profile-likelihood scans
(Fig.~\ref{fig:all_fits}).
 
\begin{table}[t]
\centering
\renewcommand{\arraystretch}{1.3}
\setlength{\tabcolsep}{10pt}
\caption{Effective isomeric yield ratios from the three irradiations, with $1\sigma$ uncertainties and fit quality.}
\label{tab:results}
\begin{tabular}{l c c}
\toprule
Dataset & $\mathrm{IYR_{eff}}$ & $\chi^2/\mathrm{ndof}$ \\
\midrule
3EL  & $0.01652 \pm 0.00035$ & $153.4/128 = 1.20$ \\
CT   & $0.02039 \pm 0.00060$ & $131.4/101 = 1.30$ \\
tPNT & $0.01718 \pm 0.00042$ & $81.7/84 = 0.97$  \\
\bottomrule
\end{tabular}
\end{table}

\section{Conclusions}
\label{sec:conclusions}
 
The effective isomeric yield ratio of the
$^{134}\mathrm{Xe}(n,\gamma)^{135}\mathrm{Xe}$ reaction has been measured in three distinct
neutron fields of the UT Austin TRIGA Mark~II reactor, obtaining
$\mathrm{IYR_{eff}} = 0.01718 \pm 0.00042$ (tPNT),
$0.01652 \pm 0.00035$ (3EL), and
$0.02039 \pm 0.00060$ (CT), each determined to a few percent. The three
values are not consistent with a single number. The two softer spectra, tPNT
and 3EL, agree to within about $1\sigma$, while the hardest spectrum, CT,
$47.7\%$ thermal, gives the largest ratio, roughly $19\%$ above the tPNT value
and separated from both softer runs by several standard deviations. 
The elevated
ratio in the hardest-spectrum run hints at an energy dependence of the isomeric
yield ratio, though the three runs alone do not establish a monotonic trend. 
 
The present values lie above the three previous determinations of this ratio,
$0.0113 \pm 0.0014$~\cite{Kondaiah1968}, $0.011 \pm 0.004$~\cite{Beer1991}, and
$0.013 \pm 0.002$~\cite{Belov2001}, which were made in different and, in the
earlier cases, uncharacterized neutron fields. They also lie above the full
range of TALYS~2.2 predictions ($0.00422$--$0.01100$ across the level-density
and $\gamma$-strength combinations surveyed, default $0.00498$), so that the
statistical model underpredicts the measured ratio here, the opposite of the
overprediction trend reported elsewhere~\cite{Cannarozzo2023}. These
comparisons are made as benchmarks rather than conclusions, a quantitative confrontation
with theory is left to future work.
 
The principal result of this work is the measurement and analysis method itself.
By fitting the full time dependence of the $526.6$-to-$249.8$~keV count-rate
ratio to the Bateman solutions with a penalized MINUIT likelihood, in which the
flux, cross sections, emission probabilities, half-lives, and detection
efficiency all enter as constrained nuisance parameters, the isomeric yield
ratio is extracted at the few-percent level while propagating every systematic
input, and the resulting fits leave all nuisance parameters within a small
fraction of their priors. This framework is now being extended to additional
datasets with foil-unfolded flux spectra and cadmium-covered irradiations, which
isolate the epithermal component directly and will allow the energy dependence
seen here to be mapped across well-characterized neutron fields.

\begin{table*}
\caption{\label{tab:parameters}%
Nuclear and experimental parameters used in the $^{134}$Xe$(n,\gamma)^{135}$Xe
isomeric yield ratio analysis for all three datasets, labeled by irradiation
position: 3EL (Jul 3), CT (Aug 1), and tPNT (Jan 16).
Uncertainties are absolute ($1\sigma$).
Effective cross sections $\sigma_\mathrm{eff}$ are spectrum-weighted values for the
TRIGA reactor flux at each irradiation condition.}
\begin{ruledtabular}
\begin{tabular}{lccc}
\multicolumn{4}{l}{Nuclear data (common to all datasets)} \\[2pt]
Parameter & \multicolumn{3}{c}{Value} \\
\hline
$T_{1/2}(^{135\mathrm{g}}$Xe$)$ \cite{Singh2008}
  & \multicolumn{3}{c}{$32904 \pm 72$ s} \\
$T_{1/2}(^{135\mathrm{m}}$Xe$)$ \cite{Singh2008}
  & \multicolumn{3}{c}{$917.4 \pm 3.0$ s} \\
$I_{\gamma,\mathrm{m}}$ (526.6\,keV) \cite{Galan2008comments}
  & \multicolumn{3}{c}{$0.8084 \pm 0.0025$} \\
$I_{\gamma,\mathrm{g}}$ (249.8\,keV) \cite{Li2013}
  & \multicolumn{3}{c}{$0.896 \pm 0.018$} \\
Branching ratio (IT) \cite{Galan2008comments}
  & \multicolumn{3}{c}{$0.99996 \pm 0.00002$} \\
\hline\hline
\multicolumn{4}{l}{Dataset-specific parameters} \\[2pt]
Parameter & 3EL & CT & tPNT \\
\hline
$\varepsilon_{527/250}$
  & $0.5919 \pm 0.0009$ & $0.5202 \pm 0.0016$ & $0.6091 \pm 0.0021$ \\
$\sigma_\mathrm{eff}(^{135\mathrm{g}}$Xe$)$ ($10^{-18}$ cm$^{2}$) \cite{Pritychenko2025}
  & $1.26 \pm 0.08$ & $1.13 \pm 0.07$ & $1.72 \pm 0.10$ \\
$\sigma_\mathrm{eff}(^{135\mathrm{m}}$Xe$)$ ($10^{-19}$ cm$^{2}$) \cite{Koning2019TENDL}
  & $4.8 \pm 2.4$ & $4.2 \pm 2.1$ & $6.5 \pm 3.2$ \\
$\sigma_\mathrm{eff}(^{134}$Xe$)$ ($10^{-25}$ cm$^{2}$) \cite{Mughabghab2018}
  & $1.20 \pm 0.09$ & $1.07 \pm 0.08$ & $1.56 \pm 0.12$ \\
$t_\mathrm{irr}$ (s)
  & $105 \pm 11$ & $3610 \pm 36$ & $10.0 \pm 0.1$ \\
$\phi$ ($10^{12}$ n\,cm$^{-2}$\,s$^{-1}$)
  & $3.1 \pm 0.9$ & $3.2 \pm 1.0$ & $3.93 \pm 0.16$ \\
\end{tabular}
\end{ruledtabular}
\end{table*}

\section{Acknowledgments}
\label{sec:acknowledgments}

This work is supported by Nuclear Science User Facilities Rapid Turnaround Experiment 25-5447, the University of Dallas Donald A. Cowan Physics Institute, the United States Department of Energy Award DE-NE0009527
`Impact of Research Reactors to Education' to University of Texas at Austin, and by the State of Texas through the Texas Nuclear Digital Twin Program at The University of Texas at Austin.

\appendix*

\section{Fitting Procedure\label{app:peak_fitting}}

\begin{figure}[H]
\centering
\vspace{5pt}
\includegraphics[trim=20mm 0mm 20mm 0mm, clip, width=1\columnwidth]{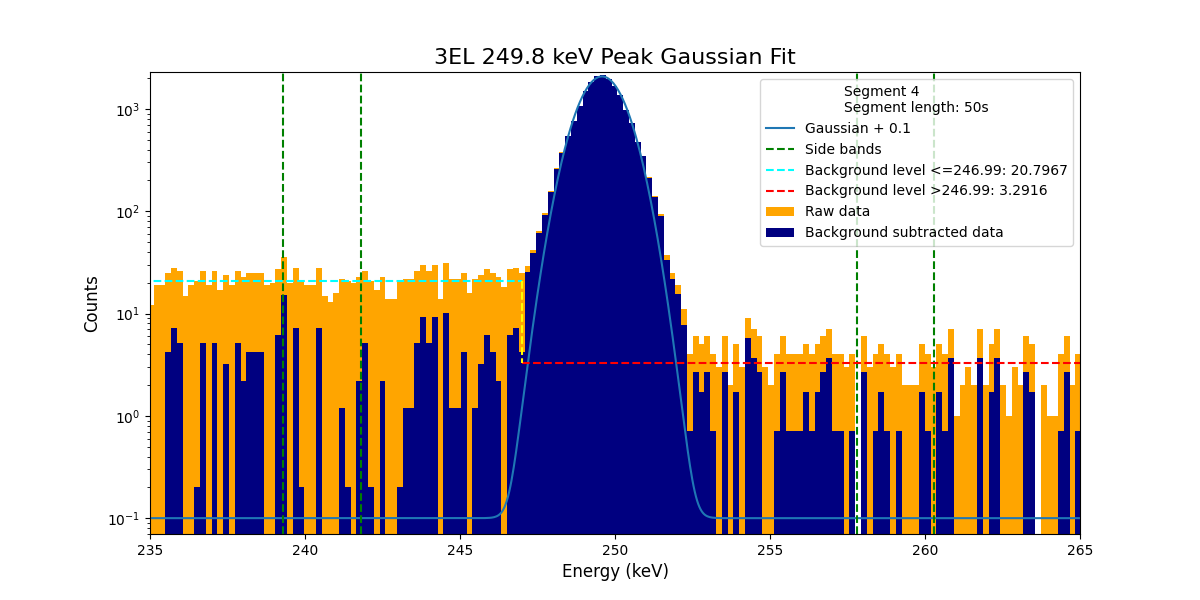}
\caption{\label{fig:gauss_fit} The orange and blue histograms represent data before and after the step function background subtraction. The sidebands and derived background levels are represented with dashed lines. A fitted Gaussian curve is shown for reference, though the peak area is calculated as all points within the region of interest.}
\end{figure}

\begin{figure*}
\includegraphics[width=\textwidth]{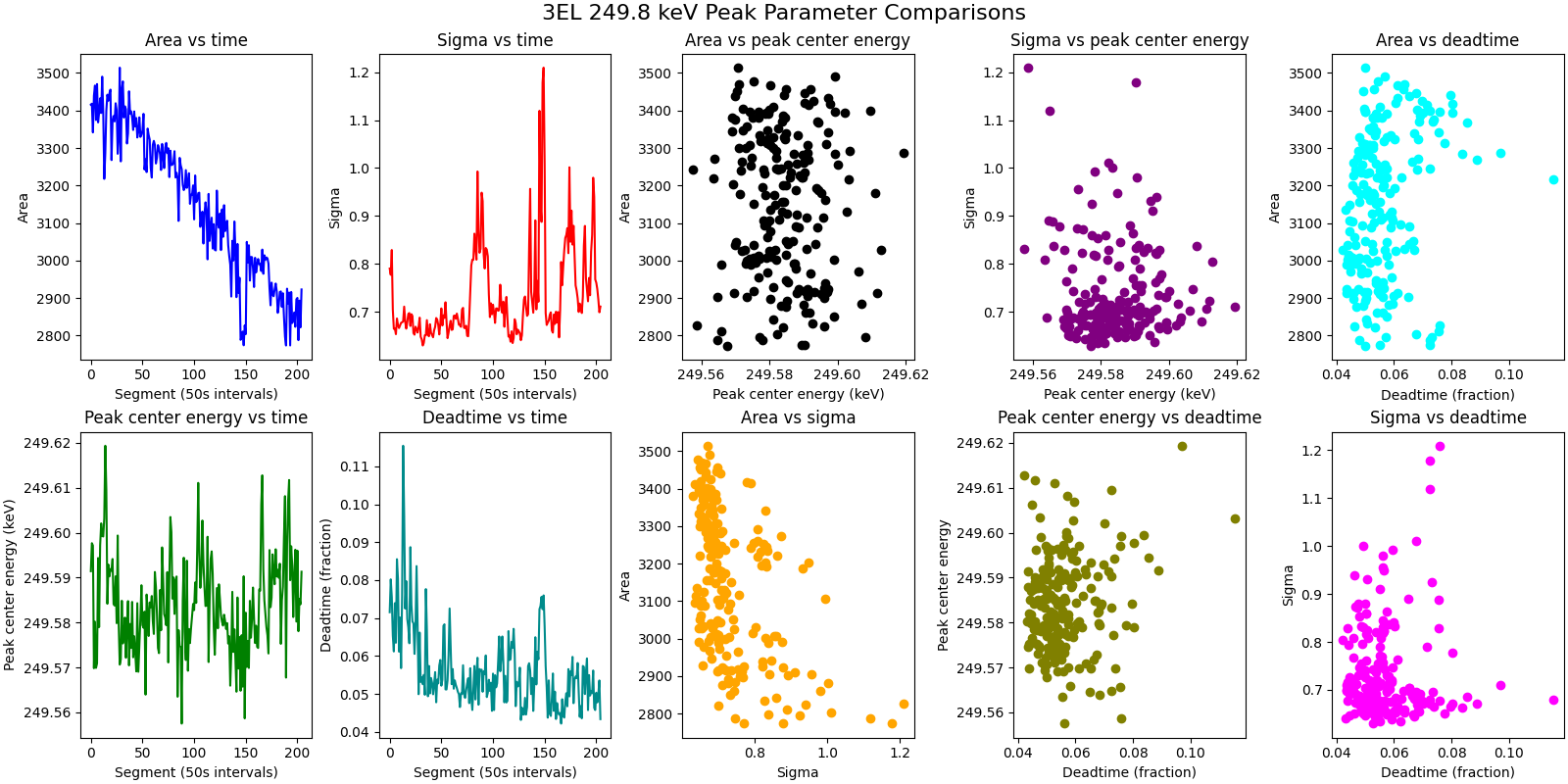}
\caption{\label{fig:parameter_plots}Diagnostic comparisons between time, detector dead-time, and the mean of, sigma of, and area under the Gaussian fit. Graph set shows data used from the first three hours of the sample taken at 3EL, focusing on the $\gamma$-ray peak at 249.8 keV. Similar graph sets were made for peaks at 526.6 keV and 608.2 keV.}
\end{figure*}

\begin{figure}
\includegraphics[width=1\columnwidth]{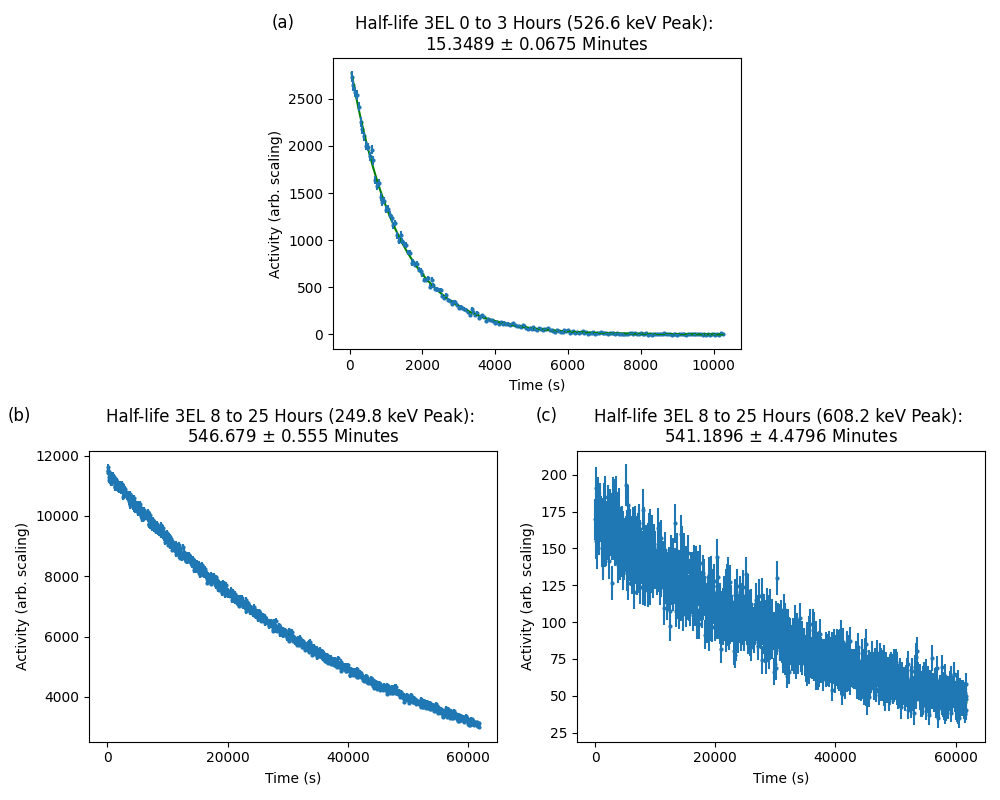}
\caption{\label{fig:halflifeplots} Graphical half-life representation of a) the $^{135\text{m}}$Xe $\gamma$-ray peak at 526.6 keV; b) the $^{135}$Xe peak at 249.8 keV; and c) a second, less prominent, $^{135}$Xe peak at 608.2 keV. Different data collection time intervals were used for accurate measurements.}
\end{figure}

The Maestro-Pro software provided by ORTEC was used for $\gamma$-ray spectroscopy, and the data was acquired and saved in list mode format, as this records the time of each $\gamma$-ray interaction with the detector. List mode format was chosen because it allowed greater flexibility for analysis of radionuclide half-lives and other time-dependent properties. This format also recorded the live-time of the detector, which was used to determine and subtract the dead-time from the data using a Python script written by the authors for this purpose. Several other scripts were written for this experiment \cite{Github}, one of which performed background subtraction on the spectra, focusing on the peaks of interest. A Gaussian function was first fitted to the peak of interest to determine its centroid. Then, a step function was fitted to the peak and surrounding area which subtracted the average background from each side of the peak. Another Gaussian function was then fitted to the peak to account for the background subtraction (Fig. \ref{fig:gauss_fit}).
In order to be insensitive to non-Gaussian deviations, all background-subtracted counts between 5 keV below and 5 keV above the centroid were summed for analysis purposes.
Because list mode was used to store the data, time-dependence of the detector performance and peak shapes were evaluated. This raised concerns about an apparent broadening of the peak at some time intervals.
Closer investigation of several peak and measurement properties revealed no unusual correlations between parameters (Fig. \ref{fig:parameter_plots}), and the measured half-lives of all the isotopes were relatively consistent with accepted values, confirming the validity of this measurement (Fig. \ref{fig:halflifeplots}, Table \ref{tab:half-lives}). One possible explanation for this issue is that, at the time of data collection, the HPGe detector was registering excessive electrical and mechanical noise. This issue was subsequently resolved by moving electrical equipment, shielding cables, and replacing the cooling system. The previously used ORTEC Mobius Recycler Condensing Liquid Nitrogen Cooling System was replaced with a conventional liquid nitrogen dewar. 




\begin{table*}
\caption{\label{tab:half-lives} Half-life measured and accepted values with percent error, along with the percent difference between mean values.}
\begin{ruledtabular}
\begin{tabular}{lccccc}
Peak (keV) and Corresponding State & 249.8 ($^{135}$Xe) & 526.6 ($^{135\text{m}}$Xe) & 608.2 ($^{135}$Xe)\\
\hline
Measured Half-life (minutes) & 546.68 $\pm$ 0.56 & 15.349 $\pm$ 0.068 & 541.19 $\pm$ 4.48 \\
Measured Half-life Percent Error & 0.1 & 0.4 & 0.8 \\
Accepted Half-life (minutes) & 548.4 $\pm$ 1.2 & 15.287 $\pm$ 0.020 & 548.4 $\pm$ 1.2 \\
Accepted Half-life Percent Error & 0.2 & 0.1 & 0.2 \\
Percent Difference Between Half-lives & 0.3 & 0.4 & 1.3 \\
\end{tabular}
\end{ruledtabular}
\end{table*}

\bibliography{apssamp}

\end{document}